\documentclass[12pt]{spieman}  
\usepackage{amsmath,amsfonts,amssymb}
\usepackage{graphicx}
\usepackage{setspace}
\usepackage{tocloft}
\newcommand{\ks}[1]{#1}
\usepackage{siunitx}

\title{A fully scalable platform for near-field and far-field interactions in alkali vapor - photonic integrated circuits}

\author[a,b,*]{Peter Riley}
\author[c,d]{Rahul Shrestha}
\author[c,d]{Khoi Tuan Hoang}
\author[d]{Daron Westly}
\author[a]{John Kitching}
\author[a]{Matthew T. Hummon}
\author[c,d,*]{Kartik Srinivasan}
\affil[a]{National Institute of Standards and Technology, Time and Frequency Division, 325 Broadway, Boulder 80305, Colorado, USA}
\affil[b]{University of Colorado Boulder, Department of Physics, 390 UCB, Boulder 80309, Colorado, USA}
\affil[c]{Joint Quantum Institute, NIST/University of Maryland, 4296 Stadium Drive, College Park, Maryland 20742, USA}
\affil[d]{National Institute of Standards and Technology, Microsystems and Nanotechnology Division, 100 Bureau Drive, Gaithersburg, Maryland 20899, USA}

\cftpagenumbersoff{figure}
\cftpagenumbersoff{table} 
\begin{document} 
\maketitle

\begin{abstract}
Alkali vapor cells are a cornerstone of atomic, molecular, and optical physics with broad applications in quantum sensing, timekeeping, and metrology. Miniaturization of these cells and their incorporation into photonic integrated circuits (PICs) is of general interest, both for practical deployment and for studying different regimes of light-matter interaction. Recent years have seen significant progress in combining vapor cells with photonic integrated circuits (PICs). Here, we demonstrate a PIC-vapor cell platform that supports both far-field and near-field atomic vapor spectroscopy. This platform is based on anodic bonding of PICs to borosilicate glass structures and incorporates alkali pill dispensers, with the full process compatible with wafer-scale fabrication. We implement two different approaches for integrating the PICs with the borosilicate structures and show that in both cases, anodic bonding produces hermetic seals that support sub-Doppler atomic vapor spectroscopy. Finally, we demonstrate PIC-based alkali vapor spectroscopy using both grating-coupled (far-field) and evanescent waveguide (near-field) approaches. Our work sets the stage for future applications of alkali vapor - PIC devices in quantum technologies.
\end{abstract}


{\noindent \footnotesize\textbf{*}Peter Riley, \linkable{peter.riley@colorado.edu}; Kartik Srinivasan, \linkable{kartik.srinivasan@nist.gov} }

\section{Introduction}
Atomic vapor cells form the heart of many quantum technologies. Atoms in the vapor phase form well-understood, inherently identical systems that can be interrogated with electromagnetic radiation with remarkable precision. Although atomic spectroscopy has been a powerful tool for probing fundamental physics for decades, a key to translating these experiments to real-world environments is the miniaturization of atomic vapor cells using microfabrication processes common to the MEMS community~\cite{kitching_chip-scale_2018-1}. Atomic vapor cells based on alkali metals are easily integrable into robust, field-deployable systems that can take advantage of well-controlled atomic physics systems while also leveraging the scalability and low cost of MEMS fabrication\cite{liew_microfabricated_2004,ji_wafer-level_2017, bopp_wafer-level_2021}.

MEMS vapor cells have had great success in field-deployable systems, in particular microwave frequency references \cite{knappe_microfabricated_2004} and quantum sensors\cite{schwindt_chip-scale_2004}. More recently, optical clocks based on narrow-line optical transitions in alkali vapors promise fractional frequency stability below \(10^{-14}\)\cite{andeweg_active_2026}. Alkali vapor cells have also been used to implement quantum memories, leveraging the long-lived internal states of atoms to store and retrieve quantum information~\cite{katz_coupling_2021,mottola_optical_2023}. Alkali vapor magnetometers and RF quantum sensors offer the ability to remotely detect electric\cite{holloway_electric_2017,pandiyan_micro-electro-mechanical_2025} and magnetic fields in an SI-traceable fashion, with applications in biomedical science \cite{bison_dynamical_2003,xia_magnetoencephalography_2006} and navigation\cite{muradoglu_quantum-assured_2025}.

The integration of alkali vapor cells with photonic integrated circuits, or PICs, is a natural progression in the development of scalable, low cost quantum systems\cite{yang_atomic_2007, hummon_photonic_2018}. This combination offers many important opportunities since PICs can provide routing, interference, spectral filtering, and directing of light fields to and from the alkali vapors, providing a microfabricated alternative to free-space components typically used for these tasks. Moreover, the strong optical field confinement and long photon lifetimes available in PIC structures such as microresonators enhance light-matter interactions\cite{stern_strong_2017, zektzer_chip-scale_2020}, which can help enable a variety of different resources for quantum computation and communication\cite{austin_vapor-cavity-qed_2026}. Such device developments can realize great impact if their production is truly scalable, placing requirements on full device integration, including both PIC fabrication and vapor cell incorporation.

While PICs offer the ability to reduce the complexity and cost of atomic spectroscopy systems, their integration with atomic vapor cells also expands the types of atomic spectroscopy that are accessible. For example, PICs can be used to perform free-space spectroscopy on atomic vapors by coupling light out of the guided mode into a beam propagating normal to the PIC surface\cite{dakss_grating_1970,kim_photonic_2018,hummon_photonic_2018,niffenegger_integrated_2020,mcgehee_magneto-optical_2021, sebbag_demonstration_2021,isichenko_photonic_2023}. Alternatively, 
the evanescent field of the guided mode can  be used to interact with the atomic vapor \cite{stern_nanoscale_2013, zektzer_nanoscale_2021, ritter_atomic_2015,ritter_coupling_2016,ritter_coupling_2018, skljarow_integrating_2020,skljarow_purcell-enhanced_2022}. The unique architecture of these atomic clad waveguide experiments allows for new near-field spectroscopy \ks{experiments} to be performed, \ks{with the potential for ultra-compact devices with waveguide input and output ports for integration with other PIC components.} 

\begin{figure*}
    \centering
    \includegraphics[width=0.9\textwidth]{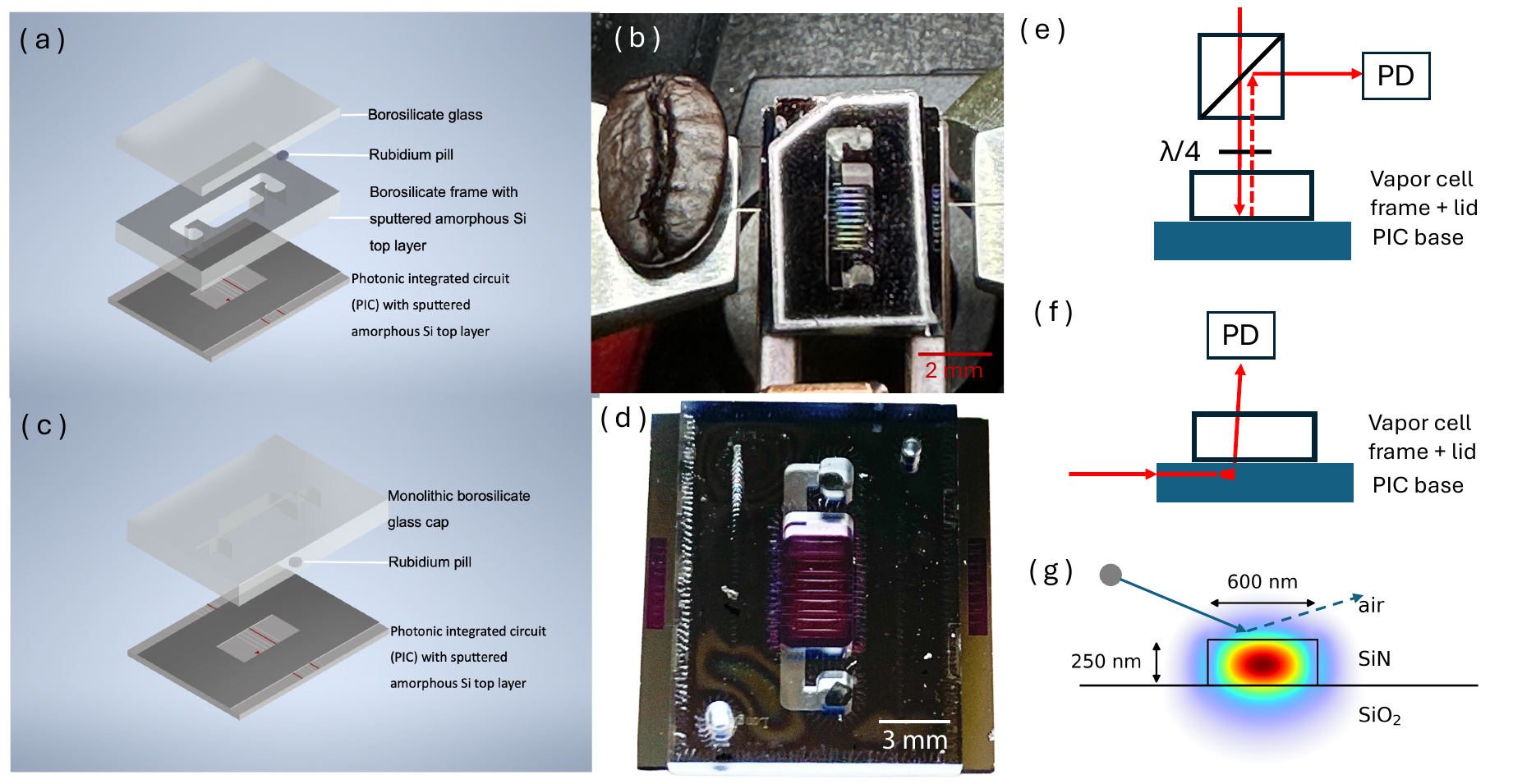}%
    \caption{\label{fig1} Overview of alkali vapor photonic integrated circuit (PIC) platform. (a) Illustration of the three-layer architecture for the alkali vapor - PIC device.  From bottom to top, the PIC layer, which also forms the vapor cell base, a borosilicate glass frame layer that contains the rubidium dispenser pill source, and a transparent borosilicate glass lid. Sputtered thin-film amorphous Si layers are used for anodic bonding of the frame layer to the PIC layer and the lid layer to the frame layer. (b) Photograph of a completed device installed on a heated baseplate with adjacent stages for alignment of lensed fibers for coupling light on and off the chip.  A coffee bean is shown for scale. (c) Illustration of the two-layer architecture.  From bottom to top, the PIC layer and the laser-written glass cap that houses the Rb dispenser pill. A sputtered amorphous silicon layer is used for anodic bonding of the two pieces together. (d) A photograph of a two-layer device. Schematic illustrating (e) far-field \ks{(i.e., free-space)}
    interaction with the device, with a free-space laser interrogating the vapor cell through its top window; (f) far-field interaction using a PIC waveguide-to-grating coupler; (g) near-field vapor-PIC interaction, wherein the rubidium vapor interacts with the evanescent mode of an air-clad PIC waveguide.
        }%
\end{figure*}

Performing atomic spectroscopy with PICs in an integrated package is an exciting and active area of research\cite{mcbride_demonstration_2025,shrestha_enabling_2026}. Yet these experiments generally rely on bulky high vacuum systems or epoxy to integrate the atomic vapor with the PIC, which limits operating temperature, reliability, device lifetime, size, and scalability. \ks{Recently, however, there have been multiple reports of improved integration methods for compact vapor-PIC cells. One notable} example is the recent work of Grosman et al. \cite{grosman_waferscale_2025}, where a wafer-scale process combining PICs and vapor cells via anodic bonding was shown. In addition, we have recently shown \cite{shrestha_enabling_2026} how to mitigate adverse interactions between Rb and air-clad photonics in \ks{similar} ultra-compact systems, \ks{based on anodic bonding and incorporating} alkali dispenser pills, through low-power pill activation and a thermal desorption laser.  

Here, we provide an extensive description of the platform utilized in our prior work\cite{riley_evanescent_2025, shrestha_enabling_2026}, focusing on the overall fabrication process and extending its application space to  include both near-field and far-field devices. We additionally show two different methods for combining the PICs (which form the base of the vapor cells) with borosilicate structures that comprise the vapor cell walls and top lids, based on two-piece and monolithic cap geometries that are both compatible with wafer-scale microfabrication. We then assess the performance of our PIC vapor cells through a series of spectroscopy measurements. We first perform typical free-space measurements, showing that the quality of cell fabrication (in particular the hermeticity of the bonds) is sufficient for supporting sub-Doppler spectroscopy in both type of PIC vapor cell geometries. We then focus on PIC-based spectroscopy, and demonstrate both PIC-to-free-space (grating based) spectroscopy and PIC waveguide evanescent spectroscopy of Rb vapor.

\section{Platform}
We present two different architectures for creating devices that incorporate a PIC together with a microfabricated vapor cell (Figure 1). Both architectures utilize a silicon-nitride based PIC that forms the base of the cell, but differ in the approach used to complete the vapor cell with micromachined borosilicate glass layers. The three-layer architecture (Fig.~1(a)) utilizes a conventionally-machined borosilicate glass frame and a flat borosilicate glass cap and will be referred to as the `two-piece cap'. The two-layer architecture (Fig.~1(c)) utilizes a single-piece borosilicate glass cap produced by laser-induced etching and welding, and will be referred to as the 'monolithic cap'. We begin by describing the PIC fabrication that is common to both.

\begin{figure*}
    \centering
    \includegraphics[width=\textwidth]{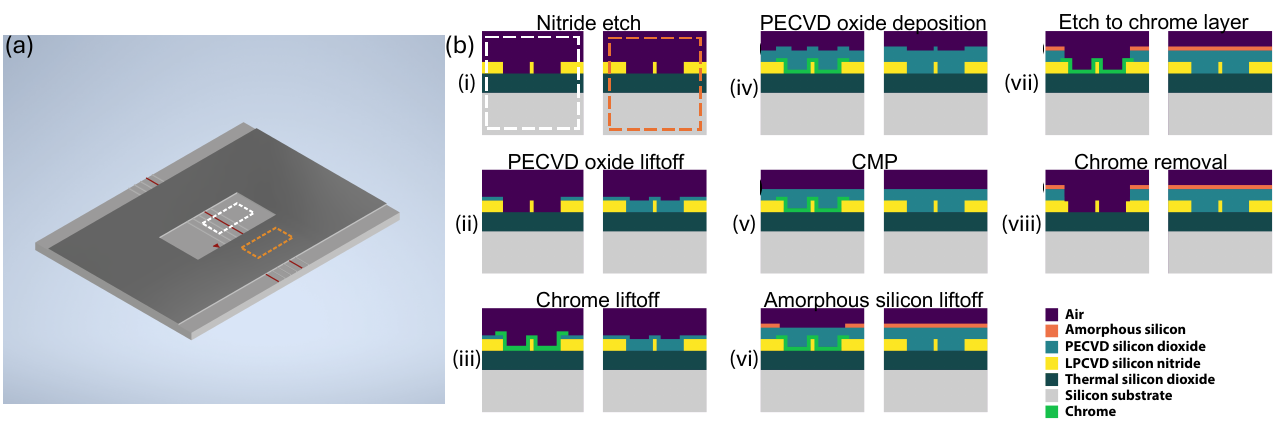}%
    \caption{\label{fig2} Process flow for fabrication of a planarized PIC for subsequent integration with atomic vapor layers. (a) Schematic depiction of a single die, with air-clad (white dotted line) and oxide-clad (orange dotted line) regions indicated. (b) Sequence of process steps after patterning of the silicon nitride waveguide layer (yellow). For each step the left (right) schematic shows the layer stack in the air (SiO$_2$) clad regions.}%
\end{figure*}

\begin{figure}[b!]
    \includegraphics[width=16cm]{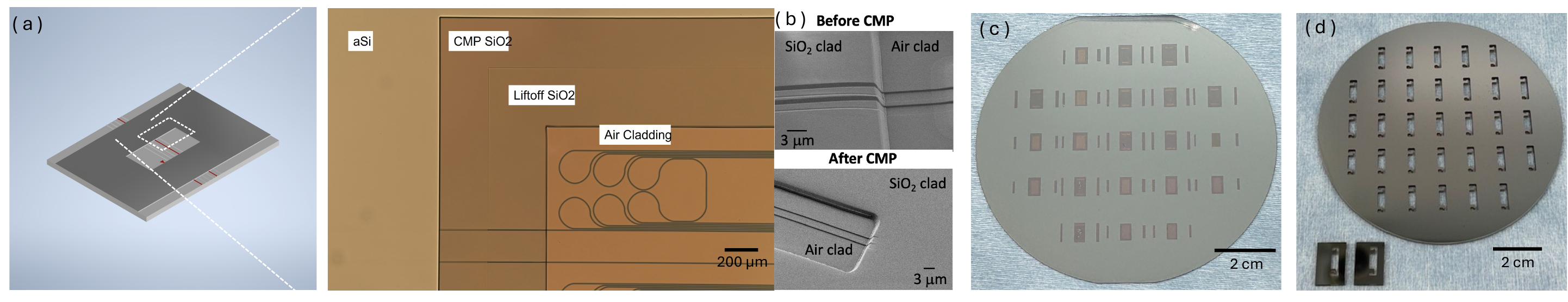}%
    \caption{\label{fig3} (a) Planarized PIC schematic and optical microscope image of the PIC at the interface of the anodic bonding and air-clad regions after completion of photonic fabrication steps (i)-(viii) in Fig.~2, with labels indicating the top deposition layer for each region. (b) (top) SEM image showing photonic device features near the beginning of the process flow (step ii from Fig.~2(b)). The SiO$_2$ layer retains the trench features from the underlying SiN layer. These trenches can provide paths that allow for the intrusion of gases into the atomic vapor cell, preventing a hermetic seal from being formed. (bottom) SEM image of device after the CMP process (step viii shown in Fig.~2(b)), showing how the topography in the SiO$_2$ layer has been removed. (c) Photograph of a completed \qty{100}{mm} diameter wafer with patterned PIC features. (d) Photograph of a patterned \qty{100}{mm} diameter glass frame wafer with a top layer of amorphous silicon.}%
\end{figure}

\subsection{PIC fabrication}
The fabrication of the PICs is summarized in Figure 2. It follows a standard SiN process flow~\cite{moille_tailoring_2021} on a 100~mm diameter wafer with the addition of a chemical-mechanical planarization (CMP) process. Briefly, waveguides are fabricated in a \qty{250}{nm} thick stoichiometric silicon nitride (Si$_3$N$_4$, or SiN) layer grown by low pressure chemical vapor deposition (LPCVD) on a thermally-oxidized silicon substrate. The SiN layer is patterned using electron-beam lithography using a positive tone photoresist followed by CHF$_3$-based reactive ion etching and wet chemical processes to remove accumulated polymer deposition from the dry etch and remnant electron-beam resist (Fig.~2(b), step i). We have also been able to fabricate the PIC layer utilizing i-line stepper based photolithography or a combination of photolithography and electron-beam lithography processes. After SiN waveguide layer definition, a selective SiO$_2$ upper cladding is applied through a liftoff process~\cite{moille_tailoring_2021}, resulting in well-defined air-clad regions to allow the atomic vapor to interact with the evanescent mode of the waveguide, with SiO$_2$ coating the rest of the wafer, including regions intended for far-field interaction using PIC waveguide-to-grating structures (Fig.~2(b), step ii). 

However, the SiO$_2$ cladding layer is known to conform to the underlying buried structures, leaving depressed features (corresponding to the regions in which the SiN was removed in waveguide definition) that would ruin the hermetic seal of an integrated device, as shown in the top panel of Figure 3(b). In order to planarize the PIC surface and make it suitable for bonding, CMP of the SiO$_2$ surface must be done. To prepare the PICs for CMP, the regions intended for air cladding are covered with chrome through a liftoff process (Fig.~2(b), step iii) and additional PECVD SiO$_2$ is deposited across the wafer (step iv). This protects the intended air clad regions from the particle slurry and polishing pad that are used in the CMP process. Next, CMP is used to remove 500~nm to 1000~nm of the SiO$_2$ cladding (step v). This planarizes the SiO$_2$ surface of the PICs sufficiently to ensure that a hermetic seal can be achieved. 

Following CMP, a \qty{325}{nm} layer of amorphous silicon is selectively deposited outside of the intended air-clad regions through a liftoff process (Step vi). This allows us to bond borosilicate glass frames to the PIC surface using anodic bonding, a process that generally requires monolithic doped glass and silicon or metal chips \cite{wallis_field_1969, kanda_mechanism_1990}. Although bonds between borosilicate glass and silicon are standard in MEMS vapor cell fabrication\cite{liew_microfabricated_2004}, thin films of deposited glass and silicon have been used to create alternate geometries \cite{berthold_glass--glass_2000, sebbag_demonstration_2021}. An additional step of patterned photolithography and etching must be performed to access the protective chrome layer (step vii). Once this has been completed, the chrome layer is removed to re-expose the SiN waveguides in the desired air-clad regions (Step viii). The final product is shown in Figure 3(a),  with each of the different liftoff regions on the PIC visible.

\subsection{Bonding stack}
For the two-piece cap design, the bonding stack consists of the aforementioned PIC, a conventionally-machined borosilicate frame, and the flat borosilicate cap. Both of these layers are fabricated on the wafer scale and subsequently diced to facilitate smaller research-level bonding runs (Fig.~3d). Although bonding and testing was performed on die-level chips, every step of the fabrication and bonding procedure can be straightforwardly extended to the wafer scale. The borosilicate glass frames are prepared as follows. First, a 100 mm glass wafer is patterned via ultrasonic machining by an external vendor. Next, a \qty{325}{nm} layer of amorphous silicon layer is sputtered onto the top side of the wafer to make the surface suitable for anodic bonding to the borosilicate glass caps. The glass caps are cut into dimensions matching the frames via dicing or waterjet machining.

The first anodic bond connecting the PIC to the glass frame is performed on a hotplate under ambient conditions. Typical bonding parameters are 600 V and \qty{300}{\degreeCelsius}. Once a reduced bonding current indicates a complete bond, the bonded PIC-frame stack (referred to as a `preform') is removed. The side chambers of the frame are populated with commercially-available rubidium pill-type dispensers. Non-evaporative getters (NEGs) can also be added to reduce background gas pressure in the completed device in order to make the platform suitable for applications that require narrow-linewidth spectroscopy\cite{martinez_chip-scale_2023}.
The preform is then topped with a borosilicate glass lid and placed into a vacuum bonding chamber. Once the stack has been pumped down to $<1$~mPa levels, the glass frame and glass caps are connected via anodic bonding with similar parameters to the first ambient bond. This final bond produces a hermetically sealed device with low background gas pressures\cite{kitching_chip-scale_2018-1}, and the process is compatible with nitrogen back-filling required to produce buffer gas cells that are suitable for magnetometry and clock applications \cite{hasegawa_microfabrication_2011, dyer_nitrogen_2023}. 

\begin{figure}[b!]
    \includegraphics[width=16cm]{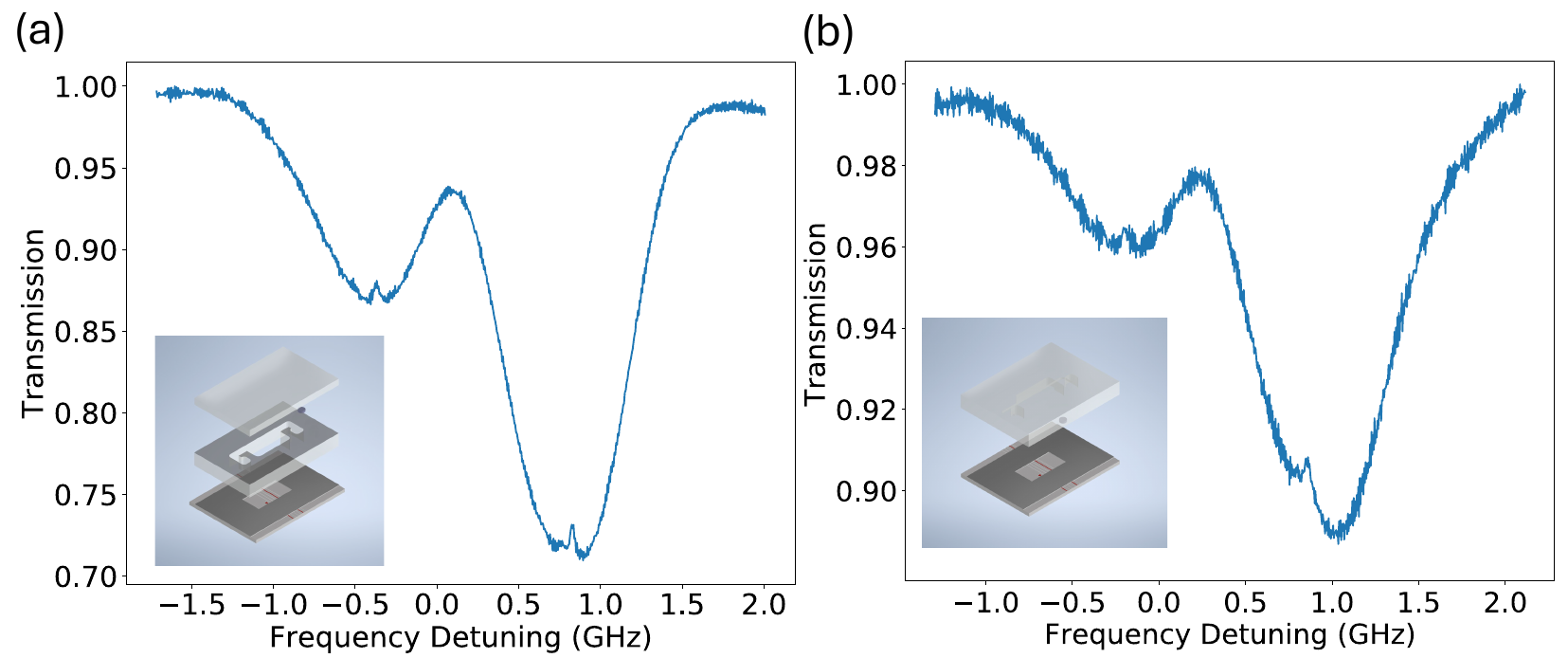}%
    \caption{\label{fig4} Free space spectroscopy performed on (a) two-piece cap and (b) and monolithic cap devices. The large dips within the spectra are Doppler-broadened absorption features for $^{85}\mathrm{Rb}$ and $^{87}\mathrm{Rb}$ at \qty{780}{nm}, with sub-Doppler features present within the Doppler-broadened dips.}%
\end{figure}

For the monolithic cap design, the bonding stack consists of the aforementioned PIC and a laser-written glass cap. These caps are custom-made by a commercial vendor and consists of borosilicate glass that has been patterned with an ultrafast laser. This patterning creates regions in the glass with differential etching speeds, which allows them to be patterned and etched into arbitrary structures\cite{lucivero_laser-written_2022}. \ks{As the etched surface can be rough, the caps that we use consist of a fully etched frame that is laser welded to a flat piece of borosilicate glass, providing improved optical clarity for the top window.} The side chambers are populated with Rb dispensers and the stack placed into a vacuum bonding chamber for sealing. This procedure mirrors the final bond in the two-piece cap design. Although this design resulted in successful hermetic seals and integrated PIC-vapor cell devices, the bonding yield of this architecture was notably lower than the two-piece cap architectures. Further investigation is needed to understand the root cause of this lower yield. 

Once the integrated device has been hermetically sealed, rubidium vapor is released from the dispenser pills. In Ref. \citenum{shrestha_enabling_2026}, we focused on minimizing degradation of the air-clad devices through low-power ($\approx$~100 mW) pulsed activation of the dispenser pill and use of a thermal desorption laser that runs through the waveguide while Rb is dispensed. Such pulsed activation results in a system operating outside of solid-vapor equilibrium, with the Rb density depending on the laser power, pulse length, and cell temperature, and the Rb vapor decays shortly ($\approx$~1 min) after the laser pulses are stopped, through adsorption of the Rb onto the vapor cell walls and lid.  In contrast, here we focus on the `stable' activation regime commonly used in clock and magnetometer applications\cite{douahi_vapour_2007,martinez_chip-scale_2023}, where solid-vapor equilibrium is maintained after the laser is turned off and Rb density is subsequently determined by the cell temperature. This vapor contains $^{85}\mathrm{Rb}$ and $^{87}\mathrm{Rb}$ isotopes in natural abundance. Once alkali vapor has been released the devices are ready for far-field and near-field spectroscopy.

\section{Experimental Results} 

\subsection{Free space}

We first interrogate the integrated PIC-vapor cell devices through standard far-field spectroscopy, akin to that used in well-established technologies such as chip-scale atomic clocks, magnetometers, and NMR gyroscopes\cite{kitching_chip-scale_2018-1}. In these applications a laser beam is directed through the science region of the vapor cell, where it interacts with alkali atoms when the laser frequency is tuned on-resonance with atomic transitions. As a demonstration of the suitability of this platform for these applications, we performed saturated absorption spectroscopy by interrogating the D2 lines of the rubidium vapor with a distributed Bragg reflector laser at \qty{780}{nm}. While a more conventional experiment uses a MEMS vapor cell with two clear windows and produces a counter-propagating beam by splitting the free-space laser with polarizing prisms\cite{knappe_microfabricated_2007}, here we use the PIC layer as a retroreflecting surface (Fig.~1(e)). This allows for a more compact experimental geometry. Representative spectra obtained from devices within our platform, consisting of the $5\mathrm{S}_{1/2}$, F = 2 → $5\mathrm{P}_{3/2}$, F’ = 1 and 2 transitions, are shown in Figure 4. The presence of sub-Doppler features implies a background gas pressure below $100$~Pa in the cell\cite{lei_collisional_2025}. Note that sub-Doppler features are visible in both the two-piece (Fig.~4(a)) and monolithic (Fig.~4(b)) cap geometries, indicating that good hermetic seals can be realized in either case. With the addition of NEGs or buffer gas, we anticipate that cells fabricated through our process could also be used for a two-photon rubidium optical clock, coherent population trapping microwave atomic clock, or magnetometer.

\begin{figure}
    \includegraphics[width=16cm]{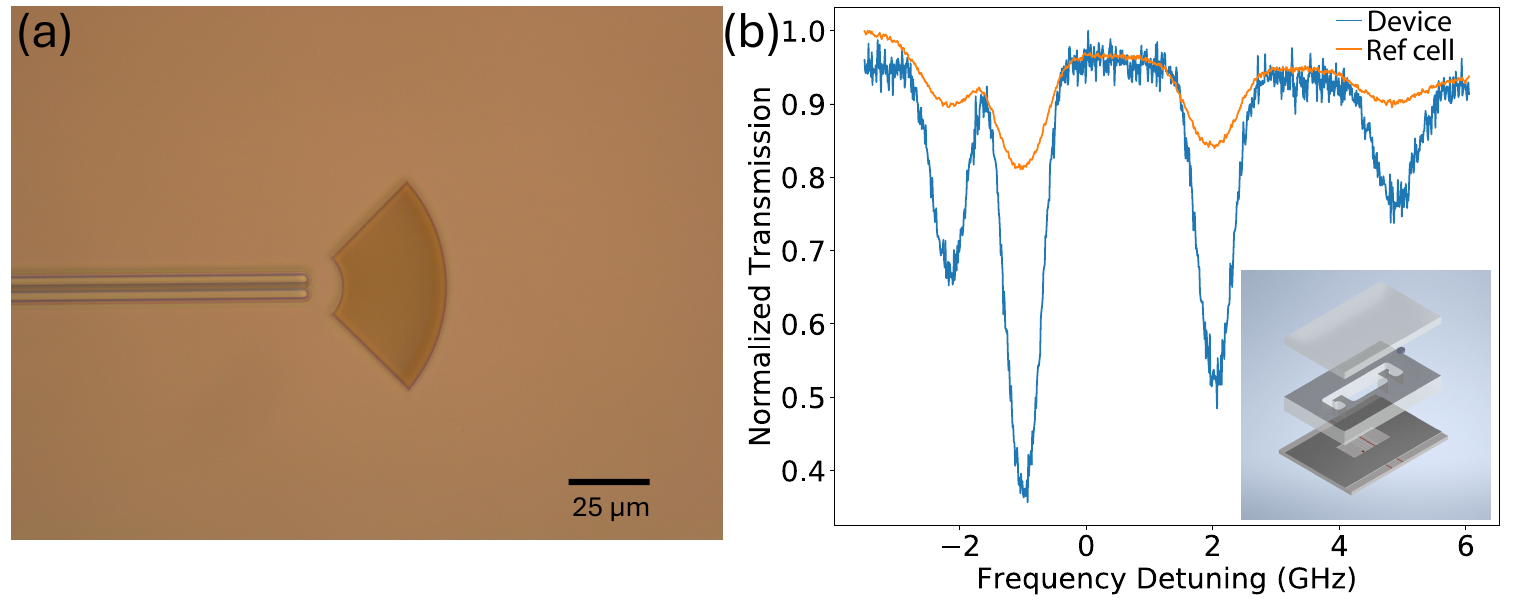}%
    \caption{\label{fig5} Far-field spectroscopy of a two-piece cap device via a PIC waveguide-to-grating coupler.  (a) Optical microscope image of the grating coupler. (b)  Rb absorption spectrum (blue) recorded with a probe beam emitted from the grating coupler. The Doppler-broadened absorption spectrum from a reference vapor cell is shown in orange.}%
\end{figure}

\subsection{PIC-based grating spectroscopy} 

A promising application for PIC - vapor cell integrated devices is in the atomic frequency reference in an optical atomic clock\cite{newman_architecture_2019}. Past architectures have relied on integrating vapor cells with PICs by simply placing or epoxying vapor cells to the PIC surface\cite{hummon_photonic_2018}, limiting the integration possibilities of such a device. Such approaches also result in the addition of an extra glass surface between the photonics and the atomic vapor, resulting in increased loss of laser power or modification of the polarization of the laser beam. 

The platform presented in this paper allows light emitted from SiO$_2$-clad grating couplers fabricated within the PIC layer to propagate as a free-space beam and interact directly with the atomic vapor, without intermediate interfaces. In such a device, light is coupled from an optical fiber into a PIC waveguide, which terminates in a grating (Fig.~1(f), Fig.~5(a)) whose parameters (period and duty cycle) are chosen to diffract the light into the cell at near-normal incidence. These grating couplers are located outside of the SiO$_2$ liftoff region and are therefore fully clad in SiO$_2$ so that the guided mode of the waveguide leading to the grating cannot interact with the atomic vapor. A representative spectrum from such a grating-coupled device, shown here for a two-piece cap structure, is shown in Fig.~5(b). Although the single-pass geometry used here permits only Doppler-broadened spectroscopy of the rubidium D2 lines, the platform could be extended to saturated absorption spectroscopy by adding a partially reflective retroreflecting mirror. In addition, previously developed techniques for increasing the diffracted beam size through techniques such as tailored slab mode coupling and grating apodization~\cite{kim_photonic_2018} are fully compatible with our platform.

\subsection{PIC waveguide evanescent spectroscopy}
Finally, we consider near-field spectroscopy of the alkali vapor using the evanescent field of an air-clad PIC waveguide. We detail the SiN waveguide geometry, the atom-light interaction, and the measured absorption spectrum.

\begin{figure}
    \includegraphics[width=16cm]{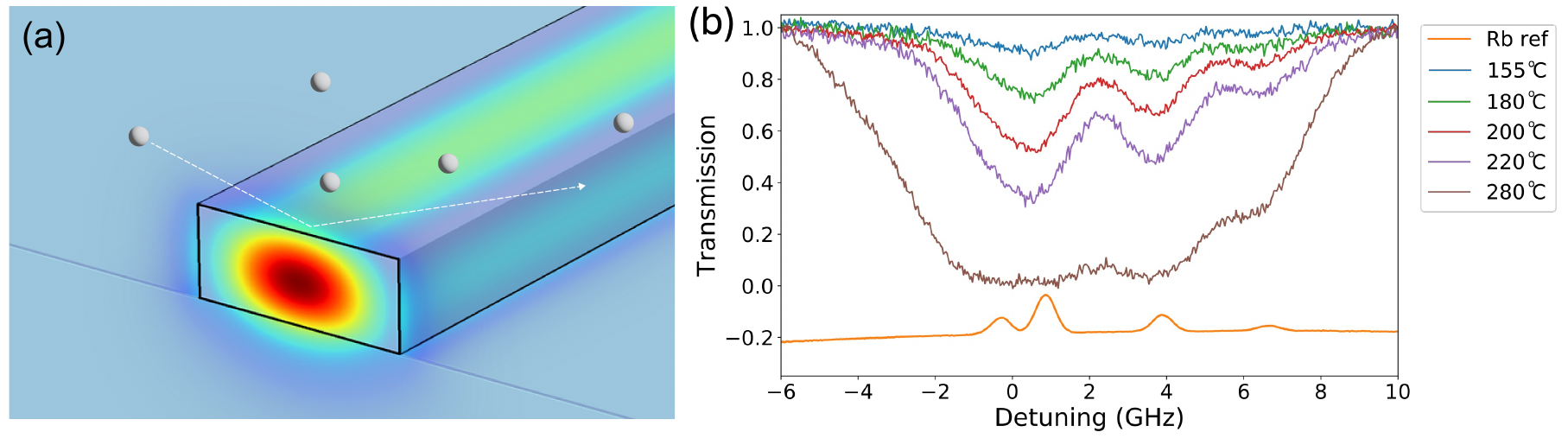}%
    \caption{\label{fig6} \ks{Absorption spectroscopy based on the evanescent field of an air-clad SiN waveguide.} (a) Schematic illustrating thermal rubidium atoms interacting with the evanescent mode of the guided light. (b) Absorption spectroscopy recorded using a 60 $\mu$m long atomic-clad waveguide for sample mount temperatures ranging from \qtyrange{155}{280}{\degreeCelsius}. The spectrum of a reference cell is shown in orange.}%
\end{figure}

Atomic clad waveguide spectroscopy \cite{stern_nanoscale_2013} differs from most other spectroscopy experiments in that the atoms do not interact with the field of a laser beam propagating in free-space, but rather interact with the evanescent field within the air cladding of a waveguide as light is guided by the high-index core. Numerical simulations show that with SiN waveguides that are \qty{600}{nm} wide by \qty{250}{nm} tall, about 8~\% of the field \ks{is located} outside the waveguide \ks{core} in a region above the surface. As the atoms that make up the atomic vapor move ballistically through the cell, some portion of them travel through this evanescent tail (Fig.~6(a)). When the atoms are on-resonance with the guided light, they are able to absorb light, which can then be detected as reduced transmission of signal in the edge-coupled output. The small mode field size leads to increased transit-time broadening but is promising for other forms of atomic spectroscopy. In particular, the reduced mode volume can increase atom-cavity coupling when simple waveguides are replaced with microresonators~\cite{hendrickson_all-optical-switching_2013,alaeian_cavity_2020,zektzer_strong_2024-1}. This platform can form the basis for many quantum resources based on cavity quantum electrodynamics\cite{austin_vapor-cavity-qed_2026}.

We present evanescent absorption spectroscopy in a 60 $\mu$m long waveguide fabricated in devices with a two-piece cap. Light is edge-coupled into the SiN waveguide via a lensed optical fiber. The light then propagates across the width of the PIC, passing through a region where the SiO$_2$ cladding has been lifted off, here in a 60 $\mu$m long region. In this region the evanescent mode of the light can interact with the Rb atomic vapor. Following this, the light is edge-coupled off the chip using a second lensed fiber and absorption is detected. A series of normalized transmission spectra as a function of device temperature are shown in Fig.~6(b). Our fully-integrated platform allows us to operate devices hundreds of degrees higher than can be accessed with epoxy-bonded devices (where temperatures are typically restricted to $\lesssim$~120~$^{\circ}$C), while maintaining a more compact and scalable architecture than experiments that rely on actively-pumped geometries. Spectroscopy with such a short path length is typically inaccessible in other integrated architectures but is possible in this fully integrated platform, with resonant absorption above 98\% occurring at the highest temperature despite the short path length. This platform is therefore of particular interest in experiments that require elevated temperatures or short path lengths \cite{grosman_chip_2026}.

\section{Discussion / Conclusion} 
In conclusion, we have described two different architectures for the integration of PICs with alkali vapor cells. Anodic bonding is used to create devices in which the PIC forms the cell base, with two-piece and monolithic borosilicate structures completing cells that house Rb pill dispenser sources. After confirming the hermeticity of the fabricated devices through observation of sub-Doppler features in far-field absorption spectroscopy, we have demonstrated their suitability for both far-field and near-field interactions via PIC grating-based and PIC waveguide-based evanescent spectroscopy, respectively.

Going forward, we anticipate several possible avenues for further work. By incorporating microresonator devices within this platform with the mitigation strategies for limiting adverse Rb-PIC interactions we recently described~\cite{shrestha_enabling_2026}, fully microfabricated devices exhibiting strong interactions at the single atom, single photon level can be realized. On the other hand, many applications in quantum sensing and timekeeping rely on optical interrogation that does not significantly perturb the atoms. Here, one can envision improving the PIC gratings\cite{yulaev_chip-scale_2024} and incorporating additional optics to enable use as a frequency reference using the two-photon rubidium transition \cite{newman_architecture_2019, andeweg_active_2026}. Engineering of the waveguide geometry to increase the size of the evanescent field~\cite{zektzer_nanoscale_2021} would limit the transit time broadening experienced in PIC waveguide spectroscopy, increasing the potential application space for ultra-compact PIC-vapor devices.

\subsection* {Acknowledgments}
The authors acknowledge partial funding support from the DARPA SAVaNT program, including through ARO contract W911NF2120106, and from the NIST-on-a-chip program.  R.S., K.T.H., and K.S acknowledge partial funding support from NSF QIS program through Award No. 2609932. The authors used Claude to assist with formatting and editing drafts during preparation of the manuscript. Gemini was used to assist in preparation of figure 6. The authors reviewed and edited all AI-assisted output and take full responsibility for the content of the publication.


\bibliography{references}   
\bibliographystyle{spiejour}   


\vspace{2ex}\noindent\textbf{Peter Riley} 
Peter Riley is a PhD candidate from the University of Colorado Boulder and the National Institute of Standards and Technology (NIST). He received his BS degree from Tufts University in 2018 and his MS degree from the University of Colorado Boulder in 2022. He is part of the Atomic Devices and Instrumentation group at NIST, where his research focuses on the integration of microfabricated alkali vapor cells with photonic integrated circuits for next-generation atomic sensors and timing devices. His work aims to enable scalable, chip-scale quantum and atomic technologies.

\vspace{1ex}
\noindent Biographies of the other authors are not available.

\end{document}